\documentclass[twocolumn]{revtex4}
\usepackage[utf8]{inputenc}
\usepackage{graphicx}
\usepackage{color}

\begin{document}

\title{Surface spin currents and the magnetoelectric effect}

\author{Pavel A. Andreev}
\email{andreevpa@my.msu.ru}

\author{V. Khvoshchinskaya}
\affiliation{Faculty of physics, Lomonosov Moscow State University, Moscow, Russian Federation, 119991.}

\date{\today}

\begin{abstract}
A generalization of the spin current model of the polarization formation due to the spin current is suggested.
The generalization appears via account of additional relativistic effects.
One term appears in addition to combination of two factors
$P^{\mu}
=\frac{\gamma}{c}\varepsilon^{\mu\alpha\beta}J^{\alpha\beta}$,
where
$P^{\mu}$ is the electric polarization vector,
$J^{\alpha\beta}$ is the spin current second rank tensor,
$\gamma$ is the gyromagnetic ratio,
$\varepsilon^{\mu\alpha\beta}$ is the Levi-Civita symbol,
$c$ is the speed of light.
Novel term is related to the concentration (particle number density) gradient of the magnetic ions.
Additional contribution appears for two regimes:
1) near the surface or the large defects with absence of magnetic ions, for the static regime;
and 2) in the volume at the longitudinal phonon propagation, for the dynamical regime.
This mechanism can give the electric polarization or spin current.
Hence, it forms surface spin currents or spin currents going on the circle mesoscopic defects.
\end{abstract}


\maketitle



\section{Introduction}

Various spin textures are under consideration in current research
\cite{Herling NL 26}, \cite{Frazier PRB 26}, \cite{Pecchio PRB 26}, \cite{Yun CP 25}.
Multiferroicity has particular interest \cite{Takahashi JPSJ 25}, \cite{Mostovoy npj 24}.
The microscopic nature of multiferroicity is the fundamental physical problem.
The spin current model demonstrates some mechanisms of the electric polarization $\textbf{P}$ formation in II-nd type multiferroics,
where the electric polarization has the spin origin \cite{Katsura PRL 05}, \cite{Tokura RPP 14}.
Originally, it is introduced for the noncollinear spin configurations like spin spirals \cite{Katsura PRL 05},
where hopping processes between two magnetic ions and the ligand (oxygen) nonmagnetic ion is considered.
It is ended up with the polarization proportional to the double vector product $[\textbf{r}_{12}\times [\textbf{S}_{1} \times\textbf{S}_{2}]]$,
where $\textbf{S}_{1}$ and $\textbf{S}_{2}$ are the spins, and $\textbf{r}_{12}$ is the distance between spins.
Corresponding coupling between the spin current tensor $J^{\alpha\beta}$
and the vector potential is considered in \cite{Tokura RPP 14} (see Sec. 2.3),
where, following Ref. \cite{Katsura PRL 05},
stated
that the spin current has the same symmetry as the electric field or electric polarization.
It allows to conclude
$\textbf{P}\sim J^{\alpha\beta}$,
or, in more accurate form,
$P^{\alpha}\sim \varepsilon^{\alpha\beta\gamma}J^{\beta\gamma}$
(see eq. 14 in Ref. \cite{Tokura RPP 14}),
where $\varepsilon^{\alpha\beta\gamma}$ is the Levi-Civita symbol.
So, the electric polarization is caused by the antisymmetric part of the second rank spin current tensor $J^{\beta\gamma}$,
while the magnetization itself (or the spin density) is the three component pseudovector structure constructed of the antisymmetric second rank tensor.

The noncollinear spin configuration produce the effective spin current,
where no motion of atoms or spins is required,
so it can be associated with the equilibrium spin spiral structures.
Obviously, the dynamical spin effects in systems with the collinear spin equilibrium generate the spin current as well,
where corresponding spin current can be associated with the flow of magnons.
This spin current follows from the representation of the spin torque of the symmetric Heisenberg exchange
(see for example \cite{Tokura RPP 14}, eqs. 15 and 16).

Analysis of the elastic properties of the magnetically ordered medium allows to give additional information on the magnetoelectric effect
\cite{AndreevTrukh JETP 24}, \cite{AndreevTrukh PS 24}.
The electric polarization leads to the electric dipole-dipole interaction and the corresponding force density in the momentum balance equation.
The magnetization leads to the number of terms in addition to the obvious magnetic dipole-dipole interaction.
It is the contribution of the exchange interaction.
It also leads to the relativistic effects such as the spin-orbit interaction.
If we consider the regime of static deformations $\textbf{u}$ we need to balance the electric dipole-dipole interaction.
It happens via the spin-orbit interaction
if the electric polarization is expressed via the spin current as
\begin{equation}\label{SCMandCCI SCM basic}
P^{\mu}
=\frac{\gamma}{c}\varepsilon^{\mu\alpha\beta}J^{\alpha\beta},
\end{equation}
which is the formal manifestation of the spin current model (SCM),
where $\gamma$ is the gyromagnetic ratio
and $c$ is the speed of light.
Combination of these terms is chosen since they contain same form of the dependence on the electric field.
However, there is additional relativistic force field containing this dependence on the electric field.
Therefore, additional term appears in equation (\ref{SCMandCCI SCM basic}).
This effect is presented in this letter
and major consequences are demonstrated.
The spin-orbit interaction interaction demonstrates its influence in different fields of the magnetic phenomena \cite{Choi AinP 25},
so the spin current model is one of many intriguing examples,
which shows the strong mathematical background.

The balance between dynamical deformations $\textbf{u}$ and the spin-orbit interaction is found
in Ref. \cite{Andreev 2026 07} (see eq. 72):
$\textbf{u}=(\gamma/mc^2)[\textbf{A}\times(\textbf{S}/n)]$,
where $m$ is the mass of the magnetic ion,
$\textbf{S}$ is the spin density,
$n$ is the particle number density,
$\textbf{A}$ is the vector potential of the electromagnetic field.
This model is called the spin-field model since the deformation and related to it electric polarization
is proportional both the spin density and the vector potential of the electromagnetic field.
It is obtained during comparison of topological and dynamical features of magnetic phenomena.
Particularly, Ref. \cite{Choi AinP 25} (see p. 21) also reviews some topological concepts in magnetism
including the skyrmion number.

If we consider the spin current model
it has no single meaning
since the spin current can have different nature.
Most straightforward meaning is related to the electron transfer as the spin carriers.
Above we described the effective spin current related to the symmetric Heisenberg exchange interaction.
However, other interactions can cause the effective spin current as well.
Two forms of the Dzylaoshinskii-Moriya interaction \cite{Camley SSR 23} of three forms
described in Ref. \cite{Andreev 2025 11} give the effective spin current,
while one of them is symmetric tensor, so it does not contribute in the electric polarization via the spin current model.
Nevertheless, one of forms of the Dzylaoshinskii-Moriya interaction
(favoring the cycloidal structure and described by the Keffer form of the vector constant)
leads to the electric polarization
as it is demonstrated in Refs. \cite{AndreevTrukh JETP 24} for the ferromagnetic materials,
and \cite{AndreevTrukh PS 24} for the antiferromagnetic multiferroics.
Corresponding polarization and the spin current are proportional to the collinear parts of spin,
while the additional term in the macroscopic form of polarization include some space dependence
$\textbf{P}=\mbox{\boldmath $\delta$}_{1}[c_{0}(\textbf{S}\cdot\textbf{S})+c_{2}(\textbf{S}\cdot\triangle\textbf{S})]$,
where $\triangle$ is the Laplacian,
$\mbox{\boldmath $\delta$}_{1}$ is the vector of the ligand shift,
$c_{0}$ and $c_{2}$ are some coefficients
(see Ref. \cite{Andreev 2026 07} after eq. 64).
The cycloid as well as other periodic spin structure shows small variation of the spin direction
at the transition from one cell to the next.
Hence, the collinear parts of spins is essential for the polarization formation
if corresponding mechanism is allowed.

All described above can be applied to the bulk materials or the interfaces,
while the model suggested below is mostly related to the interfaces and defects,
including the surface spin currents.
Here defects are assumed to contain no magnetic ions,
so he surface of the defect creates an inner surface in the sample for the spin current formation.
A large number of the interface-induced phenomena in magnetism are considered in review \cite{Hellman RMP 17},
particularly it includes the interfaces between topological insulators and ferromagnetic materials.
The spin current appearance on the surface of the ferromagnetic dielectric materials materials
can lead to further understanding and application of such interfaces.

Complete picture of the microscopic origin of multiferroicity
would allow mutual control of electric polarization and magnetism in novel devices.
The spin-orbit interaction leading to the spin current model of the polarization has relativistic nature
(and quantum nature as well).
The SOI appears from the Dirac equation
if we deal with quantum
particle moving under action of the electromagnetic field in the second-order of $v/c$ or $1/c$,
since notion of the particle velocity $v$ is the classical notion.
If we deal with interaction of two or more particles
we need to use the Breit Hamiltonian,
which can be derived from quantum electrodynamic scattering amplitude of two relativistic electrons.
It shows the contribution of a number spin related interactions and interactions related to the charge of particle with no relation to its spin.
Particularly, the the current–-current interaction,
which is the microscopic analog of
the Biot–-Savart law,
and RCKE–-electric field (RCKE–-EF) interaction,
where RCKE stands for the relativistic correction to the kinetic energy.
Simultaneous account of the RCKE and the Coulomb interaction forming microscopic electric field gives no effect in the classical physics,
but it induces a force field in the Euler equation for the velocity field/deformation evolution in the quantum regime
\cite{Ivanov Darwin} (see eq. 17) and \cite{Ivanov arxiv big 14} (see eq. 57):
\begin{equation}\label{SCMandCCI RCKE–ef F}
\textbf{F}=\frac{q\hbar^{2}}{4m^{2}c^{2}}\partial_{\beta}(n\nabla E^{\beta})
, \end{equation}
where $m$ is the mass of interacting particles.
It is the interaction of electrons in the original derivation,
while
we have interaction of pais of the magnetic ions
via effective interaction of their magnetic moments,
$q$ is the charge of the particle/ion under action of the electric field,
$c$ is the speed of light,
$\hbar$ is the Planck constant,
here also we use the tensor notations for the scalar product
$\partial_{\beta}E^{\beta}\equiv (\nabla\cdot \textbf{E})=div \textbf{E}$,
where additional elements are placed under the divergence.

The transition to the effective interaction of the magnetic moments
$\mu= \frac{e\hbar}{2mc}$
gives the representation of the force,
which includes their charge $q$
\begin{equation}\label{SCMandCCI RCKE–ef F long shorter}
\textbf{F}=\frac{\mu^{2}}{q}\partial_{\beta}(n\cdot \nabla E^{\beta})
. \end{equation}
In this form we can consider the force as the effective interaction of magnetic moments of ions and place it as a part of Euler equation
$$
m_{ION}n(\partial_{t}+\textbf{v}\cdot\nabla)\textbf{v}
=\textbf{F}
=\frac{\mu^{2}}{q}\partial_{\beta}(n\nabla E^{\beta})$$
\begin{equation}\label{SCMandCCI RCKE–ef F long}
=\frac{\mu^{2}}{q}[\partial_{\beta}n\cdot \nabla E^{\beta}+n \nabla (div \textbf{E})]
, \end{equation}
where $m_{ION}$ is the mass of magnetic ion.
Here we deal with
the further application of the first term in this equation.
So, this term can be compared with the electric dipole-dipole interaction and the part of spin-orbit interaction
\begin{equation}\label{SCMandCCI Forces DDI and SCI}
\textbf{F}=P_{\beta}\nabla E^{\beta} -\frac{\gamma}{c}\varepsilon^{\beta\mu\nu}J^{\mu\nu}\nabla E^{\beta}
, \end{equation}
see Ref. \cite{Andreev 2026 07} eq. 53 as an example.

The momentum balance appears for each species of particles, like magnetic ions or nonmagnetic ions (ligands),
or for each species of the magnetic ions, if we get several of them,
or their are distinguished on the different spin projections in the antiferromagnetic materials.
The electric polarization (the electric dipole moment density) $\textbf{P}$ is associated with the local relative shifts
of the ligand and magnetic ions, or the shift of the ligand from the bond connecting two magnetic ions.
Here we consider the polarization as a characteristic of the magnetic species,
it can be interpreted as the shift of bond between two magnetic ions from the ligand.
This statement shows the formal explanation of the polarization in the Eular equation of the magnetic ions.
Both terms in equation (\ref{SCMandCCI Forces DDI and SCI}) contain the electric field.
All species are ions, so they create collective electric field acting on each species including the magnetic ions
via the electric dipole-dipole interaction or the SOI (\ref{SCMandCCI Forces DDI and SCI}).

Let us present an additional comment on a possibility of representation of the force field (\ref{SCMandCCI RCKE–ef F}) in the form of equation (\ref{SCMandCCI RCKE–ef F long shorter}).
Originally, the force field (\ref{SCMandCCI RCKE–ef F}) and its representations appears from the Dirac equation
for the relativistic motion of the electron in an external field.
Our goal is to interpret this force field in term of interaction of ions,
particularly, we are interested in the ions with high magnetic moments.
We intend to compare different interactions in the Breit Hamiltonian usually derived for the pair of electrons
and showing a generalization of the weakly relativistic expansion of the Dirac equation.
So, we consider the dipole-dipole spin-spin interaction containing the delta-function term,
the Darwin interaction proportional the delta-function only,
and the presented above RCKE--EF, which appears from the combination of other terms of the Breit Hamiltonian described above.
The Darwin interaction and the RCKE--EF shows similarity on the level of the macroscopic mean-field description.
Hence, we compare these interactions among each other.
The interaction of electrons in the Breit Hamiltonian shows that
the magnetic moment of an object or its gyromagnetic ratio can be easily represented in terms of its charge, mass, and other fundamental constants.
So, we combine the constants in the coefficients of all considered terms in the magnetic moments using the relation for the electrons and we apply the final form for the magnetic ions later.
Obvious part is the statement that the dipole-dipole spin-spin interaction should be presented via the magnetic moments
and therefore leads to the contribution of the magnetization or the spin density in the mean-field equations.
Same interpretation we make for other discussed interactions,
while we have presented the RCKE--EF in several different forms
(\ref{SCMandCCI RCKE–ef F long shorter})
and
(\ref{SCMandCCI RCKE–ef F long}).

The spin current model (\ref{SCMandCCI SCM basic}) can be derived from the balance of forces
presented in equation (\ref{SCMandCCI Forces DDI and SCI})
\cite{AndreevTrukh JETP 24}, \cite{AndreevTrukh PS 24}.

Two terms in equation (\ref{SCMandCCI Forces DDI and SCI}) are a part of the force field considered in Ref. \cite{AndreevTrukh JETP 24}.
Additional terms are also discussed in Ref. \cite{Andreev 2026 07}.
Other terms have no explicit dependence on the electric field or contain the electric field in different forms,
hence they can contribute in balance of this forces for a specific value of space derivatives of the electric field.
It is possible, but they are highly specific regimes.
If we consider the possibility of the balance for the arbitrary form of the electric field
we obtain independent balance of two terms in equation (\ref{SCMandCCI Forces DDI and SCI}).
Consideration of other relativistic effects along the SOI leads to a number of terms
and one of them presented in equation (\ref{SCMandCCI RCKE–ef F}) can contribute in the balance forming the spin current model
(\ref{SCMandCCI Forces DDI and SCI}).

\section{Model}

Overall, we obtain the extended spin current model (ESCM) composed of three terms
\begin{equation}\label{SCMandCCI SCM extended}
P^{\mu}
=\frac{\gamma}{c}\varepsilon^{\mu\alpha\beta}J^{\alpha\beta}
-\frac{\mu^{2}}{q}\partial_{\mu}n
, \end{equation}
where the third term appears as an additional effect.
It can be considered as a source of the polarization or a source of the spin current
if the last term is considered as a mechanism of partial formation of one of two known terms.

In spite the fact that the last term appears from the RCKE--EF instead of the SOI,
this term can be represented via effective spin current
\begin{equation}\label{SCMandCCI SC eff RCKE--EF}
J^{\alpha\beta}_{eff}=-\frac{1}{2}\frac{c}{\gamma}\frac{\mu^{2}}{q}\varepsilon^{\alpha\beta\delta}\partial_{\delta}n, \end{equation}
since
$\partial_{\mu}n=(1/2)\varepsilon^{\mu\alpha\beta}\varepsilon^{\alpha\beta\delta}\partial_{\delta}n$.

\begin{figure}
\includegraphics[width=8cm,angle=0]{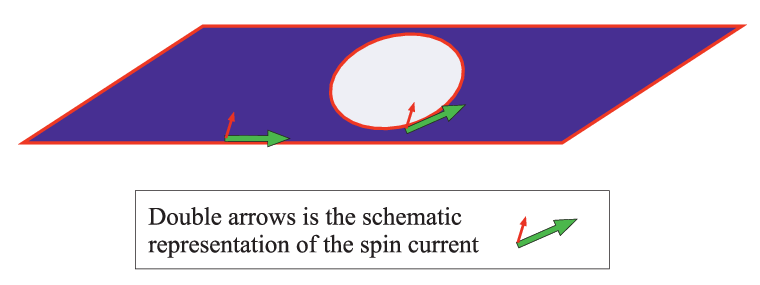}
\caption{\label{Fig 01}
(Color online)
The figure schematically shows a thin film sample
with an exaggerated plane defect in the center of sample showing the absence of atoms.
Double arrows demonstrate the spin current appearing at the surfaces of the sample
due to RCKE--EF contribution (\ref{SCMandCCI SCM extended part 1})
in the extended spin current model.}
\end{figure}

The spin current model (\ref{SCMandCCI SCM basic}) is efficient both for the volume of the sample and its surface,
while model (\ref{SCMandCCI SCM extended}) shows
the contribution of the heterogeneity of the system,
particularly,
it appears near surface.
We repeat that the concentration $n$ describes the magnetic ions,
therefore it can be replaced via the module of the magnetization $M=\mu n$,
so we can distinguish it from the full particle number density.
Another example for the novel term manifestation is the crystal defects.
Main interest is the planar defects in the films.
It can show a mesoscopic variation of the concentration
with the relatively long line surrounding this defect as the place for the spin current appearance.
Two describe examples are illustrated in Fig. \ref{Fig 01}.
Point defects may be neglegible for the mesoscopic system described within the model of continuous medium.
However, the large number of point defects can be described
via their number density $n_{D}$ and their contribution can be estimated via difference $n-n_{D}$
as an effective measure of $\nabla n$.
On the other hand, we see practical examples of wide defects of order of 10 nm,
which gives local (but mesoscopic) variations or gradients of the concentration showing a source of the third term in equation (\ref{SCMandCCI SCM extended}).

Described above can be applied for the static regime of the equilibrium spin and polarization configurations.
However, the last term in equation (\ref{SCMandCCI SCM extended}) gives additional contribution in the dynamical regime,
where nonuniform perturbations of the concentration of the magnetic ions appears at the longitudinal phonon propagation.
The acoustic phonons shows shift of the magnetic ions together with ligands,
but $n$ refers to the magnetic ions, which oscillate together with its surrounding ions.
For the optical phonons existing in oxides one finds the oscillations of the magnetic ions density relatively ligands,
hence the dynamical variation of $\nabla n$ occurs
and the third term in the ESCM reveals.
Suggested model show phenomenon which can influence different scenarios in multiferroics,
particularly, the wave phenomena \cite{Jander APL 25}, \cite{Zhang npj S 26}, \cite{Andreev 2025 10}.

\subsection{Estimations for the spin-current model}

For comparison, we present the well-known results of the spin-current model (\ref{SCMandCCI SCM basic}).

\subsubsection{Estimations for the noncollinear spins regime}

First, we can consider the electric dipole moment (edm) operator for the "noncollinear" pair of spins,
where we have the vector product of the spin operators as the source of polarization
\begin{equation}\label{SCMandCCI edm noncoll}
\textbf{d}_{ij}=\alpha_{ij}[\textbf{r}_{ij}\times[\textbf{s}_{i}\times\textbf{s}_{j}]]. \end{equation}
Coefficient $\alpha_{ij}$ is proportional to the symmetric Heisenberg exchange integral $U_{ij}$.
Obviously, such structure can be nonzero for the magnetic configurations,
where such interactions like the Dzylaoshinskii-Moriya interaction create angle between neigboring spins.
However, the polarization itself (\ref{SCMandCCI edm noncoll}) is created via the Heisenberg exchange interaction
and corresponding spin current
\begin{equation}\label{SCMandCCI SC for HEI}
J^{\alpha\beta}=
-\frac{1}{6}g_{u}\varepsilon^{\alpha\mu\nu}S^{\mu}\partial_{\beta}S^{\nu}, \end{equation}
contributes in the spin current model
to construct the electric polarization
\begin{equation}\label{SCMandCCI }
\textbf{P}=\frac{1}{3}g_{(\alpha)}
[(\textbf{S}\cdot\nabla)\textbf{S}-\textbf{S}(\nabla\cdot\textbf{S})], \end{equation}
which corresponds to the electric dipole moment (\ref{SCMandCCI edm noncoll}).
This result known for decades from original papers
\cite{Mostovoy PRL 06}, \cite{Sparavigna PRB 94}, \cite{Risinggard SR 16},
and reviews
\cite{Dong AinP 15} (see p. 533, eq. 3),
\cite{Tokura RPP 14} (it refers to the edm (\ref{SCMandCCI edm noncoll}) on p. 8, Sec. 2.3),
\cite{Mostovoy npj 24} (it also refers to the edm (\ref{SCMandCCI edm noncoll}) on p. 3, eq. 10).
Corresponding equations for the AFM materials can be found in
Refs. \cite{Andreev 2025 11}, \cite{AndreevTrukh PS 24}, \cite{Andreev 2025 10}, \cite{Andreev 2025 12}.
Here we find $g_{(\alpha)}=\int r^2 \alpha(r)d^3r \sim g_{u}$,
since coefficient $\alpha$ in (\ref{SCMandCCI edm noncoll}) is proportional to the exchange integral $U$
\cite{AndreevTrukh JETP 24}, \cite{AndreevTrukh PS 24},
so corresponding interaction constants are proportional to each other $g_{(\alpha)} \sim g_{u}$.
An estimation of polarization based on the exchange integral
$g_{u}=12 \times 10^{5}$ $cm^{3}/g$ gives $P\sim 4$ CGS $=1.6 \times 10^{-5}$ $C/m^2$.

\subsubsection{Estimations for the collinear spins regime}

The SCM based on the Dzylaoshinskii-Moriya interaction spin current of magnons
gives the expression for the electric dipole moment and
corresponding macroscopic polarization.
The electric dipole moment can be written in the well-known form \cite{Tokura RPP 14}
\begin{equation}\label{SCMandCCI edm coll}
\textbf{d}_{ij}= \mbox{\boldmath $\Pi$}_{ij} (\hat{\textbf{s}}_{i}\cdot\hat{\textbf{s}}_{j}), \end{equation}
via the effective vector constant $\mbox{\boldmath $\Pi$}_{ij}\sim \mbox{\boldmath $\delta$}$,
which can be associated with the ligand shift and the scalar part of the vector Dzylaoshinskii constant
\cite{AndreevTrukh JETP 24}, \cite{AndreevTrukh PS 24}.
Here, the ligand shift $\mbox{\boldmath $\delta$}$ is a part of Dzylaoshinskii-Moriya Hamiltonian
in the form favoring the cycloidal spin structure
(its different forms are discussed in Ref. \cite{Andreev 2025 11} and briefly in \cite{Andreev 2026 07}).

The SCM with the spin current following from the Dzylaoshinskii-Moriya spin torque
\cite{AndreevTrukh JETP 24}, \cite{AndreevTrukh PS 24}
\begin{equation}\label{SCMandCCI }
J^{\alpha\beta}=-\frac{1}{6}g_{(\beta)}\varepsilon^{\alpha\beta\gamma}\delta^{\gamma}(\textbf{S}\cdot\textbf{S}), \end{equation}
leads to the macroscopic polarization
\begin{equation}\label{SCMandCCI } \textbf{P}=\mbox{\boldmath $\delta$}\cdot c_{0} (\textbf{S}\cdot\textbf{S}), \end{equation}
which is the macroscopic form of the electric dipole moment (\ref{SCMandCCI edm coll}).
Numerical estimation of the polarization highly depend on the value of the ligand shift,
while usually it appears as a part of the Dzylaoshinskii constant or full polarization $P$.

Described above show that the generalized SCM \cite{AndreevTrukh PS 24} combines
the spin-current mechanism
suggested by Katsura, Nagaosa, and Balatsky \cite{Katsura PRL 05},
which is applied for the analysis of magnetoelectric phenomena in the spiral magnets,
\emph{and} the exchange striction mechanism \cite{Sergienko PRB 06}, \cite{Tokura RPP 14}.
However, the spin-dependent p-d hybridization does not covered by the SCM model,
being basically associated with the anisotropic interaction
\cite{Solovyev PRL 21} (see eq. 3), and
\cite{Mostovoy npj 24} (see eq. 9).
The GSCM \cite{AndreevTrukh PS 24} is an agreement with general conclusion made in Ref. \cite{Solovyev PRL 21}
that the proposed
spin-current theory is not limited to the conventional law
$\textbf{P}\sim [\textbf{r}_{ij}\times[\textbf{s}_{i}\times\textbf{s}_{j}]]$
and includes other interesting options.
Novel result of this letter (\ref{SCMandCCI SC eff RCKE--EF}) is also in agreement with this conclusion.

\section{Interpretation}

Definitely, all tree terms in the extended SCM (\ref{SCMandCCI SCM extended}) can contribute together.
However, it can be essential to consider regimes,
where pairs of these terms work together,
while one of these regimes is the SCM itself (\ref{SCMandCCI SCM basic}).
On the other hand, the reverse SCM also follows from equation (\ref{SCMandCCI SCM basic}),
where one can consider the regime,
where existing polarization creates the spin current.
It gives a formal consequences for the Landau--Lifshitz--Gilbert equation,
where the spin-orbit interaction torque reproduces as a function of the polarization (see Ref. \cite{Andreev 2026 07} eqs. 69-71).
It shows a mechanism for the appearance of the electric polarization in the spin evolution equation
and also related to the conservation of the spin helicity, the spin vorticity and the topological charge \cite{Andreev 2026 07}.

\textit{Spin current formation in the ESCM.}
In addition to the standard spin-current model (\ref{SCMandCCI SCM basic})
we consider the balance between the spin-current term
and the novel term related to the magnetization (spin density) gradient or the gradient of the magnetic ion concentration
\begin{equation}\label{SCMandCCI SCM extended part 1}
\frac{\gamma}{c}
\varepsilon^{\mu\alpha\beta}J^{\alpha\beta}
=\frac{\mu^2}{q}\partial_{\mu}n.
\end{equation}
Some effective spin currents like (\ref{SCMandCCI SC for HEI}) are proportional to the magnetization (spin density) gradient.
Hence, it is reasonable to get an additional contribution.
However, in equation (\ref{SCMandCCI SCM extended part 1}) we find no dependence of the rotation of magnetization
existing in the spin spirals, skyrmions, domain walls, etc.
It is related to the change of the magnetization module,
which is less spread regime.
As we mentioned above,
in this regime,
the spin current can appear near surface of the sample or inner surfaces surrounding defects.
Further propagation of the spin current in the sample require other mechanisms,
which can be related to the standard Heisenberg exchange magnons,
like it happens in
heterostructures.
For instance, in the spin Hall effect,
we see similar, but reverse behavior,
where magnons propagation in the magnetic material directed to the boundary connecting to the layer of the conductor with high spin-orbit interaction leads to the spin polarized electron currents.
The static effective spin current existing in equation (\ref{SCMandCCI SCM extended part 1}) cannot generate magnons,
but presence of the static near surface spin current can determine the dynamic response of such system.

\textit{Polarization formation in the ESCM.}
Forming of the electric polarization in the spin system is known for the domain walls and spiral periodic structures.
Recent development of the spin current model shows that three of four mechanism of the polarization formation of spin origin can be described within the SCM
\cite{Andreev 2025 12}, \cite{Andreev 2026 07}.
The extended SCM shows a regime for the polarization formation at the variation of the magnetization module or the concentration of the magnetic ions
\begin{equation}\label{SCMandCCI SCM extended part 2}
\textbf{P}
=-\frac{\mu}{q}\nabla M
, \end{equation}
with $M=\mu n$, for the ferromagnetic materials,
while the module of the antiferromagnetic vector should be used for the antiferromagnetic materials,
due to the RCKE--EF quantum-relativistic interaction.
Estimation based on the interfaces caused gradients of order of $1$ nm,
leads to the polarization of order of $P\sim 0.1\div1$ CGS $=0.4\div4 \times 10^{-6}$ $C/m^2$.
This contribution can contribute in the electromagnon properties as well as other spin wave excitation in multiferroics
 \cite{Andreev 2025 10}, \cite{Pimenov NP 06}, \cite{Fishman PRB 19}, \cite{Holbein PRB 23}.


\section{Conclusion}

A generalization of the spin-current model of the electric polarization in multiferroics has been suggested
applying the quantum-relativistic effect associated with the module of the magnetization.
It has been derived from the RCKE--EF quantum-relativistic interaction,
which gives same dependence of the force field in the Euler momentum balance equation as
the SOI and the electric-dipole interaction.
The final expression is proportional to the gradient of the magnetization module
(or the concentration of the magnetic ions),
so it is contributes near surface or along extensive defects containing no magnetic ions (for the static regimes)
or it appears at the optic phonons propagation as a dynamical contribution.
The novel term can be considered as a source of the electric polarization or the spin current
since it is one of three elements in the extended SCM.


\emph{DATA AVAILABILITY}:

Data sharing is not applicable to this article as no new data were
created or analyzed in this study, which is a purely theoretical one.


\emph{Acknowledgements}:
The work of P. Andreev is supported by the Russian Science Foundation under the grant No. 25-22-00064.




\end{document}